\pdfoutput=1
\documentclass{jpsj3}
\usepackage{txfonts}

\title{Spatial Effects on Economic and Social Disparities through Competitive Gift-Giving}

\author{Koya Nanahara and Hiroshi Watanabe\thanks{E-mail: hwatanabe@appi.keio.ac.jp}}
\inst{Department of Applied Physics and Physico-Informatics, Faculty of Science and Technology, Keio University, Yokohama 223-8522, Japan} 

\abst{
We study how spatially constrained interactions affect economic and social disparities in the competitive gift-giving model. Agents are placed on a square lattice, and their initial interaction weights decay as a power law of the distance between agents. The decay exponent \(a\) controls the interaction range from the fully connected to the nearest-neighbor limit. The Band--Tribe transition, at which wealth disparity emerges, occurs at nearly the same value of \(rl\) regardless of \(a\), where \(rl\) is the product of the reciprocation interest rate \(r\) and mean lifetime \(l\). In contrast, the Tribe--Chiefdom transition, at which reputation disparity also emerges, shifts to larger \(rl\) as interactions become more local; in the nearest-neighbor limit, this transition was not observed within the parameter range studied. These behaviors can be understood in terms of the effective number of interaction partners: its reduction only weakly modifies the wealth-distribution boundary but limits reputation growth through debt repayment, preventing wealth disparity from propagating to reputation disparity. Thus, spatial locality leaves the onset of economic inequality nearly unchanged while suppressing social inequality.
}
\kword{competitive gift-giving, economic disparity, social disparity, spatial interaction, agent-based model}

\begin{document}
\maketitle

\section{Introduction}

Gift-giving is a universal form of social interaction that plays an important role not only in the transfer of economic resources but also in the establishment of social relationships and the formation of social status~\cite{Sherry1983,Givi2023}. Reciprocal relationships established through gifts and reciprocation can promote cooperation among individuals while also giving rise to asymmetries in social status~\cite{Bienenstock2004,Nowak1998}. The concept of competitive altruism, in which individuals compete through altruistic behavior to enhance their reputation or establish desirable social relationships, has also been proposed~\cite{Roberts1998}. Thus, gift-giving can not only foster cooperative social relationships but also give rise to competition and social disparities among individuals.

Various mathematical and agent-based models have been proposed to understand the effects of gift-giving on society. Rouchier et al. investigated through numerical simulations how individual reputations and social hierarchies emerge through gift-giving~\cite{Rouchier2001}. Other studies have examined the scaling exponents of degree distributions in social networks formed through reciprocal resource transfers~\cite{Schnegg2006} and the spontaneous formation of ceremonial exchange networks~\cite{Ziegler2008}. Gift-giving has also been studied as a means of resource sharing, with particular attention to risk reduction against environmental fluctuations~\cite{Aktipis2011} and the effects of network structure on such risk reduction~\cite{Hao2015}. More generally, the spontaneous emergence of social hierarchies and social order from interactions among individuals has been studied from the perspective of statistical physics~\cite{Bonabeau1995,Castellano2009}.

Recently, Itao and Kaneko proposed an agent-based model describing changes in economic resources and social relationships through gift-giving and reciprocation. They demonstrated that economic and social disparities arise and distinct forms of social organization spontaneously emerge depending on the frequency of gift-giving and the magnitude of reciprocation~\cite{Itao2023}. They subsequently developed a simplified model and characterized four types of social structure, namely Band, Tribe, Chiefdom, and Kingdom, in terms of the distributions of wealth and reputation. Using numerical simulations and mean-field theory, they identified the parameter regions in which these social structures emerge~\cite{Itao2024}. However, the spatial positions of agents are not explicitly taken into account in these models, and gift-giving can occur between any pair of agents.

In real societies, interactions among individuals are subject to geographical constraints, and spatial proximity plays an important role in the formation of social networks~\cite{Barthelemy2011}. For example, analyses of friendship and communication networks have revealed a close relationship between social interactions and geographical distance~\cite{LibenNowell2005,Lambiotte2008}. Introducing spatial structure is also known to affect the nature of cooperation in evolutionary games and resource sharing~\cite{Nowak1992,Pinheiro2022}. The spatial range of interactions has been an important subject of research in both network science and statistical physics. Kleinberg introduced long-range links on a regular lattice with probabilities decaying as a power of distance and demonstrated that the decay exponent plays a crucial role in determining the efficiency of navigation through the network~\cite{Kleinberg2000}. Furthermore, in spin systems with power-law long-range interactions, critical behavior is known to change qualitatively depending on the decay exponent of the interactions~\cite{Fisher1972,Sak1973,Luijten2002}. These findings suggest that the spatial range of gift-giving interactions may also play an important role in determining the resulting social structures.

In this study, we extend the competitive gift-giving model of Itao and Kaneko~\cite{Itao2024} by placing agents on a regular lattice to incorporate spatial structure. The initial interaction weights used to select gift recipients decay as a power of the distance between agents, with the decay exponent controlling the interaction range. Using numerical simulations, we investigate the dependence of the distributions of wealth and reputation and the resulting social structures on the decay exponent. We show that the phase diagram of social structures changes with the interaction range.

The rest of the paper is organized as follows.
In Sect.~\ref{sec:method}, we describe the method.
The results are presented in Sect.~\ref{sec:results}.
Section~\ref{sec:summary} is devoted to the summary and discussion.

\section{Method} \label{sec:method}

We extend the competitive gift-giving model proposed by Itao and Kaneko by placing agents on a square lattice to incorporate spatial structure. We first describe the original Itao--Kaneko model and its analytical results, and then define its spatial extension introduced in this study.

\subsection{Model}

\subsubsection{Itao--Kaneko model}

In the Itao--Kaneko model, we consider a population of \(N\) agents, where each agent \(i\) has wealth \(w_i\) and directed interaction weights \(q_{ij}\), which count gift-giving and reciprocation transfers from agent \(i\) to agent \(j\)~\cite{Itao2024}. Initially, all interaction weights are set to unity. An agent \(i\) with no outstanding debt selects a recipient \(j\ne i\) with probability
\begin{equation}                                                
  p_{ij}=\frac{q_{ji}}{\sum_{k\ne i}q_{ki}},
  \label{eq:original-recipient}
\end{equation}
and gives its entire wealth \(w_i\) to the recipient. Thus, an agent is more likely to select a recipient who has given or returned more wealth to the agent in the past. The recipient first repays the principal \(w_i\) and then pays interest \(rw_i\), where \(r\) is the reciprocation interest rate. If the recipient cannot pay the interest in full, the unpaid amount remains as debt. Until the debt is fully repaid, the recipient makes no further gifts and uses its subsequent production to repay the debt.

At each time step, every agent produces wealth of amount \(1/l\) and dies with probability \(1/l\). Thus, \(l\) is the mean lifetime measured in time steps, and the expected lifetime production of an agent is unity. Upon death, the agent is replaced by a new agent with wealth \(1/l\), and all claims and debts involving the deceased agent are canceled. Each interaction weight is incremented by unity at every time step during which the corresponding gift-giving or repayment continues. The reputation of agent \(i\) is defined as
\begin{equation}                                                
  s_i=\frac{1}{l}\sum_k q_{ik},
  \label{eq:original-score}
\end{equation}
and increases as its gift-giving and reciprocation relationships with other agents persist.

\subsubsection{Analytical results for the Itao--Kaneko model}

In the Itao--Kaneko model, four phases were identified: Band, with neither economic nor social disparity; Tribe, with economic disparity but no social disparity; Chiefdom, with both economic and social disparities; and Kingdom, in which wealth and reputation are concentrated in a small number of agents~\cite{Itao2024}. These phases were found to be governed primarily by the product \(rl\). Itao and Kaneko provided the following analytical account of the emergence of these disparities and the transitions between the phases. Under the assumption that gift recipients are selected uniformly at random, the time evolution of the wealth of agent \(i\) can be written as
\begin{equation}                                              
  \dot{w}_i
  =\frac{1}{l}
  +r\left(w_i-\langle w\rangle\right)
  -r\left(\sum_j w_j\eta_j-\langle w\rangle\right),
  \label{eq:mean-field-wealth}
\end{equation}
where \(\eta_j\) is a random variable indicating whether agent \(i\) receives a gift from agent \(j\), and \(\langle w\rangle\) denotes the population average of wealth. The first term on the right-hand side represents production, the second term represents wealth growth due to interest, and the third term represents fluctuations arising from the random selection of gift recipients. Since both the production and death rates are \(1/l\), rescaling time by the mean lifetime \(l\) yields the product \(rl\) as the dimensionless interest rate. Thus, within the mean-field approximation, the stationary distributions and phase boundaries are governed mainly by the product \(rl\).

They estimated the condition under which the variance of the interest-driven growth term exceeds that of fluctuations due to random exchanges as
\begin{equation}                                        
  \frac{1}{1-2rl}>2-\frac{1}{N},
  \label{eq:wealth-transition}
\end{equation}
and obtained \(rl\simeq1/4\) in the large-population limit as the boundary at which the wealth distribution changes from an exponential to a power-law distribution. For \(rl<1\), most repayments are completed immediately, so that the reputation growth rate is nearly independent of wealth and the reputation distribution remains exponential.

In contrast, for \(rl>1\), gifts that cannot be reciprocated immediately become frequent. Denoting the probability that a wealthy agent \(i\) becomes a creditor by \(p\), the average reputation growth rate associated with repayable debts is estimated as~\cite{Itao2024}
\begin{equation}                                        
  \langle\dot{s}_i\rangle
  \simeq\frac{2}{l}
  +p\left|rw_i-\langle w\rangle\right|_+,
  \label{eq:mean-field-score-growth}
\end{equation}
where \(|x|_+=\max(0,x)\). For sufficiently large wealth, the constant terms can be neglected, yielding
\begin{equation}                                        
  \dot{s}_i\propto\dot{w}_i.
  \label{eq:score-wealth-growth}
\end{equation}
Consequently, the power-law distribution of wealth propagates to that of reputation. Thus, the transition from Tribe to Chiefdom requires that the reputation growth rate be proportional to the wealth growth rate through debt repayment. In the original nonspatial model, this condition corresponds to \(rl>1\). The above analysis yields three phases: Band for \(rl<1/4\), Tribe for \(1/4<rl<1\), and Chiefdom for \(rl>1\). How these phase boundaries are affected by spatial structure is discussed in Sect.~\ref{sec:spatial-boundaries}.

\subsubsection{Spatial model}

We introduce spatial dependence into the Itao--Kaneko model as follows. Agents are placed on a square lattice with periodic boundary conditions, and the initial interaction weights depend on the distance between agents. The production rate, reciprocation interest rate, and death probability are the same as in the original model described above.

\begin{figure}[htbp]
  \centering
  \includegraphics[width=\linewidth]{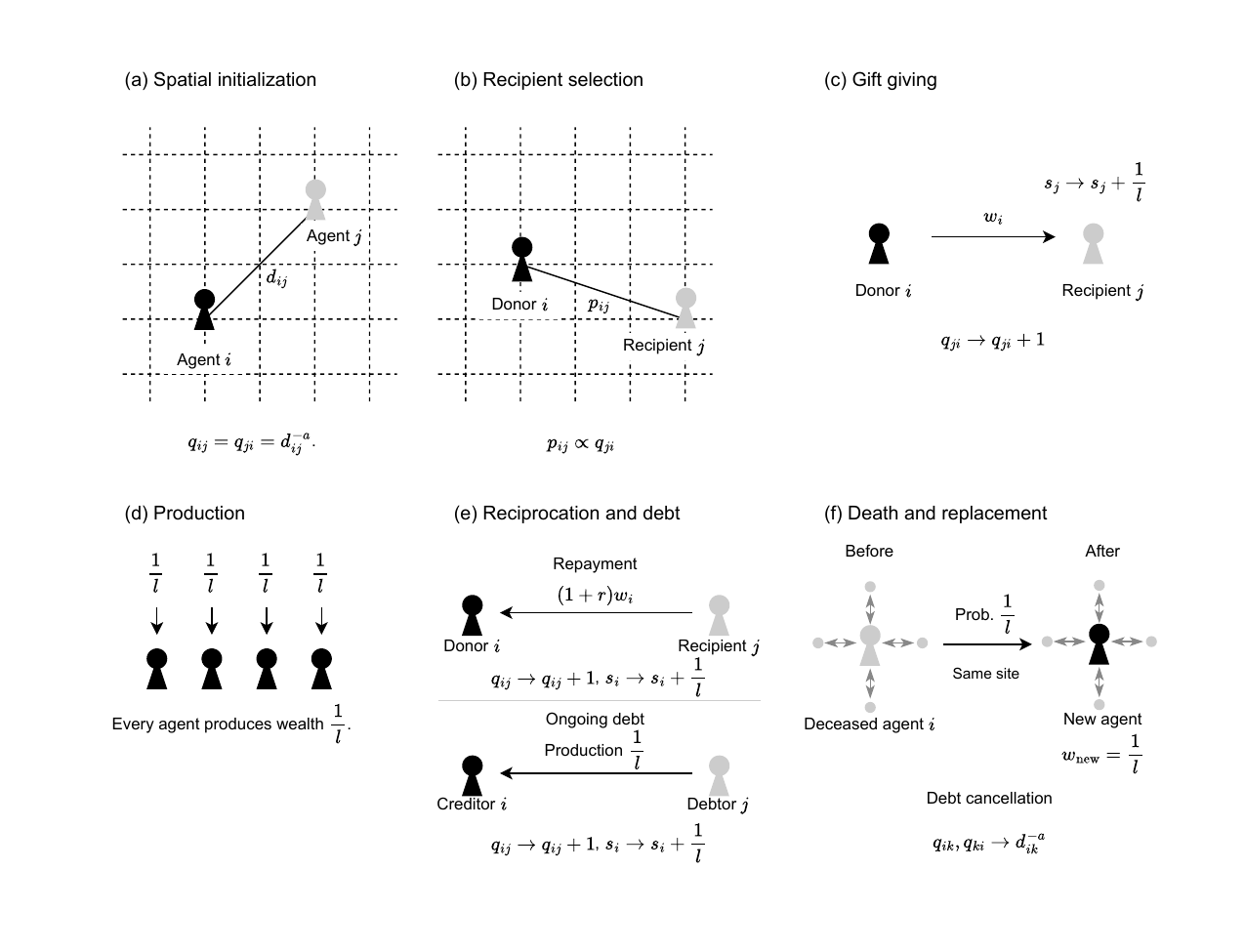}
  \caption{Schematic illustration of the spatial gift-giving model. (a) Initial interaction weights are \(q_{ij}=q_{ji}=d_{ij}^{-a}\), where \(d_{ij}\) is the minimum-image Euclidean distance under periodic boundary conditions. Panels (b)--(f) illustrate one simulation step. (b) Each debt-free donor \(i\) selects a recipient \(j\) with probability \(p_{ij}=q_{ji}/\sum_k q_{ki}\). (c) The donor gives its entire wealth \(w_i\). On registration of the gift, \(q_{ji}\) increases by unity and the recipient's reputation score \(s_j\) increases by \(1/l\). (d) Every agent produces wealth \(1/l\). (e) The upper diagram shows reciprocation from \(j\) to \(i\), with a total obligation of \((1+r)w_i\). The lower diagram shows repayment from subsequent production when debt remains. While repayment continues, \(q_{ij}\) and the creditor's reputation score \(s_i\) increase at each step. (f) Each agent dies with probability \(1/l\) and is replaced at the same site by a new agent with wealth \(1/l\). Debts and credits involving the deceased agent are canceled, and the associated interaction weights and reputation score are reset to their initial values.
  }
  \label{fig:model}
\end{figure}

Let \(d_{ij}\) denote the minimum-image Euclidean distance between distinct lattice sites \(i\) and \(j\). The directed interaction weights are initialized as
\begin{equation}
  q_{ij}=d_{ij}^{-a},
  \label{eq:spatial-weight}
\end{equation}
with \(q_{ii}=0\). The exponent \(a\) controls the interaction range: \(a=0\) gives equal initial weights for all distinct pairs, recovering the fully connected model, whereas \(a\to\infty\) restricts interactions to the four nearest neighbors [Fig.~\ref{fig:model}(a)]. These weights are subsequently reinforced through gift-giving and repayment as specified below. Each agent starts with wealth \(w_i=1/l\) and a reputation score \(s_i=b\). We set \(b=1\); the dependence on \(b\) and the rationale for this choice are discussed in Sect.~\ref{sec:phase-calc} and Fig.~\ref{fig:cv-b-dependence}.

Each simulation step consists of the following four substeps, with the sequential update and the increments of the interaction weights and reputation scores specified explicitly.

\begin{enumerate}
  \item \textit{Gift-giving}---Agents are processed sequentially in a random order. An agent \(i\) without outstanding debt at the time of its turn selects a recipient \(j\) with probability
        \begin{equation}
          p_{ij}=\frac{q_{ji}}{\sum_k q_{ki}},
          \label{eq:recipient}
        \end{equation}
        and gives its entire wealth \(w_i\) to the recipient. Self-selection is excluded by \(q_{ii}=0\). If the selected recipient already owes a debt to the donor, no gift is made and another recipient is not selected. Because the recipient's debt is registered immediately, an agent that receives a gift before its turn makes no gift in that step. On registration of a gift from \(i\) to \(j\), \(q_{ji}\) increases by unity to count the reciprocation once, and the recipient's reputation score \(s_j\) increases by \(1/l\) [Figs.~\ref{fig:model}(b) and \ref{fig:model}(c)].
        
  \item \textit{Production}---Every agent produces wealth \(1/l\) [Fig.~\ref{fig:model}(d)].
        
  \item \textit{Reciprocation and debt}---As in the original model, the recipient returns the principal first and then pays interest \(rw_i\), carrying any unpaid interest forward as debt. Outstanding debts to multiple creditors are processed in random order. At each repayment step, \(q_{ij}\) increases by unity and the creditor's reputation score \(s_i\) increases by \(1/l\), because the original gift from \(i\) to \(j\) is regarded as ongoing while \(j\) remains indebted to \(i\) [Fig.~\ref{fig:model}(e)].
        
  \item \textit{Death and replacement}---Each agent dies independently with probability \(1/l\). Its debts and claims are canceled, and it is replaced at the same site by a new agent with wealth \(1/l\) and reputation score \(b\). The incoming and outgoing interaction weights associated with the site are reset according to Eq.~\eqref{eq:spatial-weight} [Fig.~\ref{fig:model}(f)].
\end{enumerate}

\subsection{Simulation conditions}

In this study, we focus on three phases distinguished operationally by the coefficient of variation (CV), defined as \(\mathrm{CV}=\sigma/\mu\), where \(\mu\) is the sample mean and \(\sigma\) is the square root of the variance normalized by the number of samples. A distribution is classified as a power-law distribution when its CV exceeds the prescribed threshold and as an exponential distribution otherwise. In the Band phase, both distributions are classified as exponential distributions. In the Tribe phase, only the wealth distribution is classified as a power-law distribution, whereas in the Chiefdom phase, both distributions are classified as power-law distributions. The Kingdom phase considered by Itao and Kaneko is characterized not only by the forms of the distributions but also by the presence of a dominant individual corresponding to a monarch. Therefore, the Kingdom phase is beyond the scope of the present study.

We performed two sets of simulations: one to examine the forms of the wealth and reputation distributions and the other to construct phase diagrams in parameter space. In both sets of simulations, the final approximately 10\% of the total simulation steps was used as the observation period. The wealth and reputation scores of all \(N\) agents were recorded at regular intervals after the reciprocation substep and before the death and replacement substep, regardless of whether the agents would die in the corresponding time step. The sampling interval was determined from the total number of simulation steps, the number of agents, and the prescribed number of samples.

\subsubsection{Distributions and interaction-range dependence}

We used three representative parameter sets: \((r,l)=(0.01,10)\), \((0.03,30)\), and \((0.1,100)\), corresponding to Band, Tribe, and Chiefdom, respectively, in the original model. Let \(L\) denote the number of lattice sites along each side of the square lattice, so that the number of agents is \(N=L^2\). The system sizes were \(L=10\) (\(N=100\)) and \(L=40\) (\(N=1600\)).

To compare the distributions in the fully connected and nearest-neighbor limits, we simulated the spatial model with \(a=0\) for \(10^6\) time steps at \(L=10\), and the nearest-neighbor model for \(10^7\) time steps at \(L=10\) and \(10^6\) time steps at \(L=40\).

To investigate the effects of the interaction range, we performed simulations of the spatial model for \(10^6\) time steps for each of seven values of \(a\) (\(a=0,1,2,3,5,10,30\)) at both \(L=10\) and \(L=40\), and compared the results with those of the nearest-neighbor model. The data for \(a\to\infty\) in the distributions and the \(a\) dependence of the coefficients of variation were obtained using the strictly nearest-neighbor model, in which the initial interaction weights for the four nearest neighbors were set to unity and all other weights to zero.

For both sets of simulations, five independent runs were performed for each parameter set, with \(10^6\) samples recorded per run. The distributions [Figs.~\ref{fig:wealth-distribution-spatial} and \ref{fig:score-distribution-spatial}] were obtained by pooling the samples from the five runs. The coefficients of variation (Fig.~\ref{fig:cv-a-dependence}) were calculated separately for each run, and their means and standard deviations are shown. We confirmed that \(10^6\) time steps were sufficient by comparing the coefficients of variation obtained from simulations of the spatial model in the Chiefdom regime (\(a=0\), \(L=10\)) for \(10^6\) time steps (five runs) and \(10^7\) time steps (ten runs). 

\subsubsection{Construction of phase diagrams}\label{sec:phase-calc}

To construct the phase diagrams, we set \(L=10\) (\(N=100\)) and used \(9\times9=81\) combinations of \(r\) and \(l\), with nine logarithmically spaced values in each of the ranges \(r\in[0.001,0.1]\) and \(l\in[10,1000]\), covering \(rl\) from 0.01 to 100. For each combination, simulations were performed for four values of \(a\): \(a=0\), 3, 5, and 100. The case \(a=0\) corresponds to the fully connected limit, whereas \(a=100\) effectively represents the nearest-neighbor limit. The values \(a=3\) and \(a=5\) were chosen to bracket the value of \(a\) at which the coefficient of variation of the reputation scores falls below the threshold of 1.2 for the representative parameter set of Chiefdom (Fig.~\ref{fig:cv-a-dependence}). For each condition, 100 independent runs were performed, each consisting of \(10^7\) time steps with \(10^5\) recorded samples, and the results were aggregated.

For each run, the CVs were calculated separately for wealth and reputation from the recorded samples and then arithmetically averaged over the runs. Although Itao and Kaneko adopted a CV threshold of 1.1, the classification becomes ambiguous in the region of large \(rl\). To allow a larger margin for classification, we adopted a threshold of 1.2 and classified each point in the phase diagram according to whether the mean CV exceeded this threshold. Using a threshold of 1.1 instead of 1.2 shifts the Tribe--Chiefdom boundary toward smaller values of \(rl\). A cell was classified as Band if both CVs were 1.2 or less, as Tribe if only the CV of wealth exceeded 1.2, and as Chiefdom if both CVs exceeded 1.2.

Since reputation scores do not affect wealth transfers, recipient selection, or death, changing the initial value \(b\) does not alter the dynamics of the system but simply shifts all recorded reputation scores by \(b\) relative to those for \(b=0\). Thus, the CV of reputation is given by \(\mathrm{CV}(b)=\sigma_0/(\mu_0+b)\), where \(\mu_0\) and \(\sigma_0\) are the mean and standard deviation of the reputation scores for \(b=0\), respectively. We found that the resulting CV-based classification is largely insensitive to the initial reputation score in the nonspatial model over the range of \(b\) considered here, whereas it can depend on \(b\) when spatial structure is introduced.

In the previous study, the accumulated reputation score starts from \(b=0\)~\cite{Itao2024}. In the Band phase, most gifts are reciprocated immediately, and the mean reputation growth rate is approximately \(2/l\), with contributions from both gift-giving and reciprocation. Since the mean lifetime is \(l\), the expected reputation score acquired over a lifetime is approximately 2.

\begin{figure}[htbp]
  \centering
  \includegraphics[width=\linewidth]{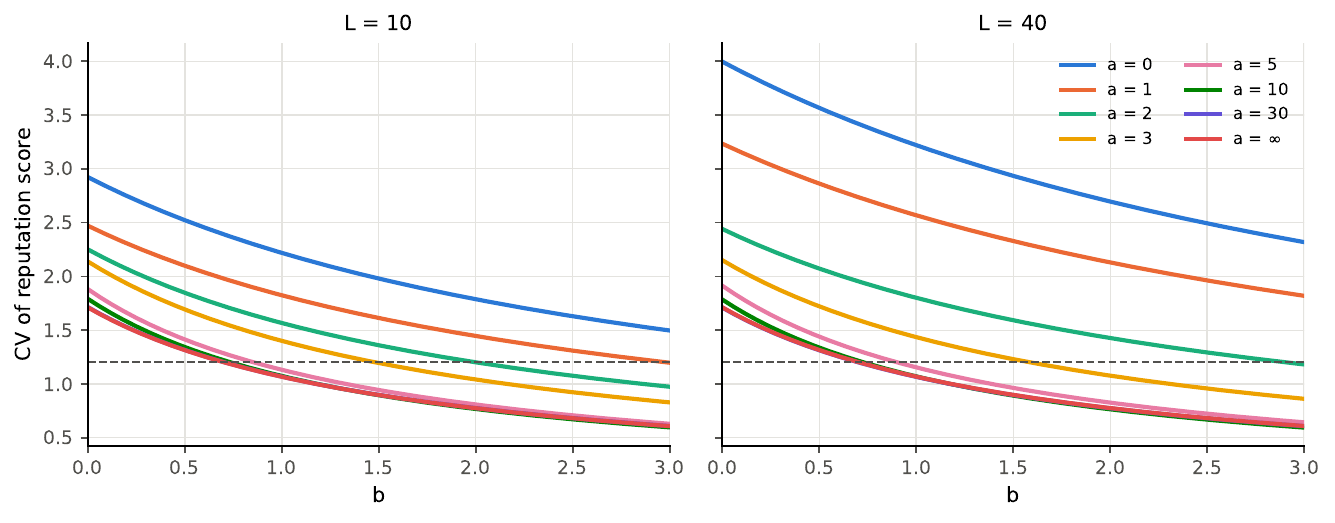}
  \caption{Dependence of the reputation score CV on the initial reputation score \(b\) in the Chiefdom regime with \((r,l)=(0.1,100)\) for \(L=10\) (\(N=100\), left) and \(L=40\) (\(N=1600\), right). Colors represent the interaction-range exponent \(a\), where \(a=\infty\) corresponds to the nearest-neighbor model. The dashed line marks the classification threshold at \(\mathrm{CV}=1.2\), and the vertical line indicates \(b=1\), the value used in this study. Each curve shows the average of \(\sigma_0/(\mu_0+b)\) over five independent runs, where \(\mu_0\) and \(\sigma_0\) are the mean and standard deviation of the score at \(b=0\).}
  \label{fig:cv-b-dependence}
\end{figure}

Figure~\ref{fig:cv-b-dependence} shows the \(b\) dependence of the CV of reputation for the representative parameter set of Chiefdom. For spatially localized interactions, the CV crosses the threshold of 1.2 as \(b\) increases from 0 to 2, changing the classification of the reputation distribution from power law to exponential under our CV criterion. Although the CV depends on the system size, the value of \(b\) at which the CV crosses the threshold is nearly independent of the system size for \(a\ge3\). In view of this sensitivity, we adopt \(b=1\), half the expected lifetime reputation gain in the Band phase, as a reference initial score for this study.

In the simulations for the distributions, we used the strictly nearest-neighbor model, in which interactions are restricted to the four nearest neighbors, corresponding to \(a=\infty\). In contrast, we used \(a=100\) to construct the phase diagrams. Since the nearest-neighbor and next-nearest-neighbor distances are 1 and \(\sqrt{2}\), respectively, the ratio of the initial interaction weight of a next-nearest neighbor to that of a nearest neighbor is \(2^{-50}\simeq8.9\times10^{-16}\) for \(a=100\). Consequently, the probability of selecting a non-nearest neighbor for the first time is extremely small. Under the simulation conditions used in this study, \(a=100\) can therefore be regarded as effectively equivalent to \(a=\infty\).

\section{Results} \label{sec:results}

\subsection{Comparison of the fully connected and nearest-neighbor limits}

\begin{figure}[htbp]
  \centering
  \includegraphics[width=\linewidth]{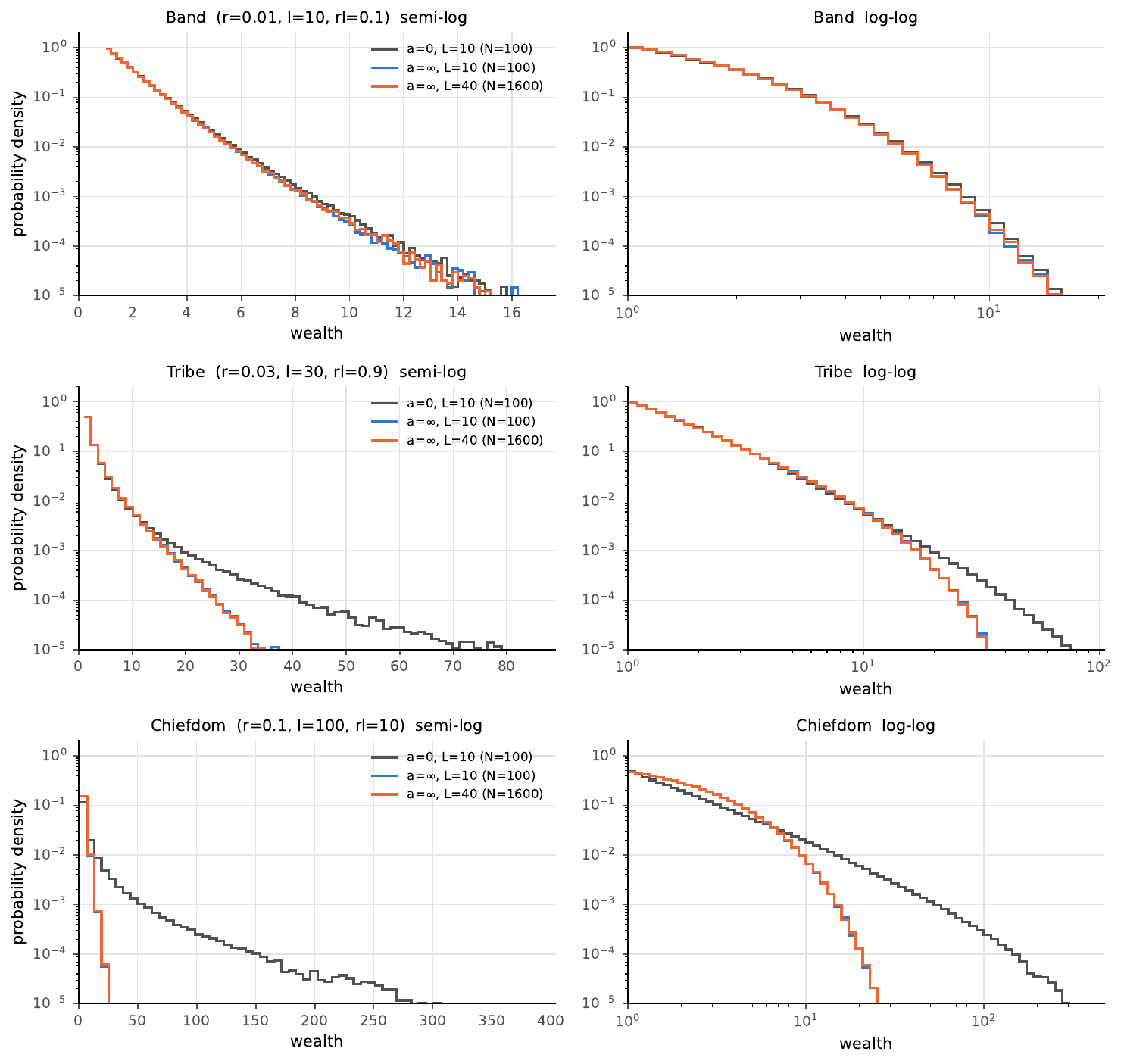}
  \caption{Wealth distributions in the fully connected limit \((a=0)\) and the nearest-neighbor limit \((a=\infty)\). Left and right columns show semi-log and log-log plots, respectively. Rows from top to bottom correspond to Band \((rl=0.1)\), Tribe \((rl=0.9)\), and Chiefdom \((rl=10)\). The \(a=0\) limit is obtained from the distance-dependent model on an \(L=10\) \((N=100)\) lattice; the \(a=\infty\) limit is obtained from the nearest-neighbor model with \(L=10\) \((N=100)\) and \(L=40\) \((N=1600)\). Only wealth values \(\ge 1\) are shown, with each distribution normalized by the number of these records. Data are combined from five independent runs.}
  \label{fig:wealth-distribution-spatial}
\end{figure}

\begin{figure}[htbp]
  \centering
  \includegraphics[width=\linewidth]{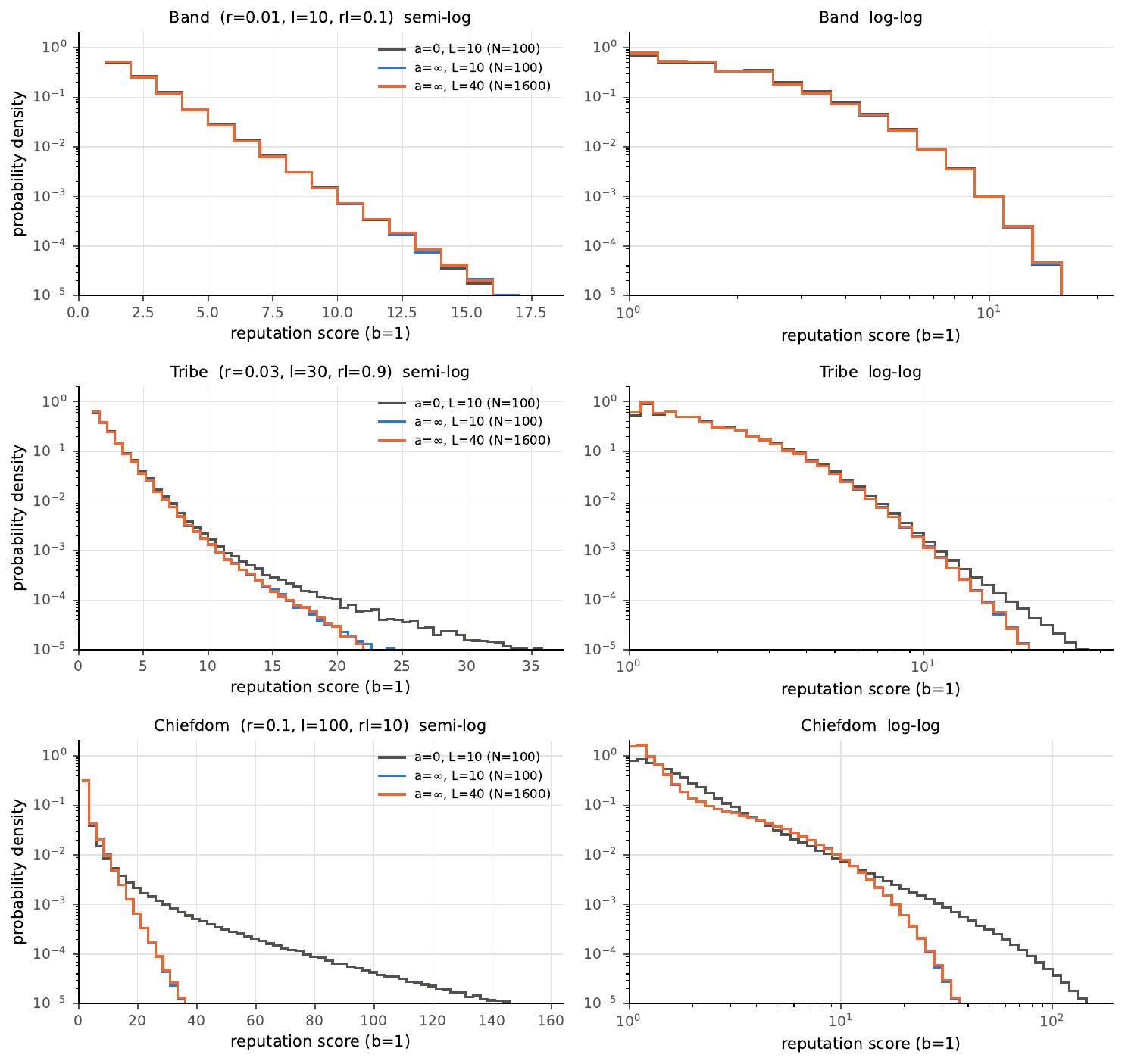}
  \caption{Reputation-score distributions in the fully connected limit \((a=0)\) and the nearest-neighbor limit \((a=\infty)\) with initial reputation score \(b=1\). Left and right columns show semi-log and log-log plots, respectively. Rows from top to bottom correspond to Band \((rl=0.1)\), Tribe \((rl=0.9)\), and Chiefdom \((rl=10)\). Simulation conditions are the same as in Fig.~\ref{fig:wealth-distribution-spatial}. Because \(b=1\), all scores are \(\ge 1\). Data are combined from five independent runs.}
  \label{fig:score-distribution-spatial}
\end{figure}

Figures~\ref{fig:wealth-distribution-spatial} and \ref{fig:score-distribution-spatial} show the distributions of wealth and reputation scores in the fully connected (\(a=0\)) and nearest-neighbor (\(a=\infty\)) limits. For the Band parameter set (\(rl=0.1\)), the distributions of both wealth and reputation scores nearly coincide in the two limits, indicating that spatial structure has little effect. For the Tribe (\(rl=0.9\)) and Chiefdom (\(rl=10\)) parameter sets, differences between the two limits appear in the tails of the distributions, with shorter tails in the nearest-neighbor limit. For the Chiefdom parameter set, the probability densities reach \(10^{-5}\) at approximately 300 for wealth and 150 for reputation scores in the fully connected limit, whereas the corresponding values in the nearest-neighbor limit are approximately 25 and 35, respectively.

The effects of spatial locality on the classification of the distributions according to the CV criterion described in Sect.~\ref{sec:phase-calc} differ between wealth and reputation scores. For the Tribe and Chiefdom parameter sets, the CV of wealth exceeds 1.2 in both limits, and the wealth distribution is classified as a power-law distribution according to the CV criterion despite the shortening of its tail. For example, for the Chiefdom parameter set at \(L=10\), the CV of wealth decreases from 7.70 at \(a=0\) to 1.84 at \(a=\infty\). In contrast, the CV of reputation scores for the Chiefdom parameter set decreases from 2.22 in the fully connected limit to 1.07 in the nearest-neighbor limit, resulting in a change in its CV-based classification from a power-law to an exponential distribution. The semilogarithmic plot in Fig.~\ref{fig:score-distribution-spatial} also shows that the reputation score distribution in the nearest-neighbor limit is nearly linear on this scale for scores greater than approximately 5.

In the nearest-neighbor limit, the distributions obtained for \(L=10\) (\(N=100\)) and \(L=40\) (\(N=1600\)) nearly overlap for both wealth and reputation scores. The CVs are also in close agreement: for the Chiefdom parameter set, the CVs of wealth are 1.84 and 1.85, respectively, while those of reputation scores are both 1.07. Furthermore, since the two limits are compared at the same population size of \(N=100\), the differences between their distributions arise from the different interaction ranges rather than from differences in population size.

\subsection{Dependence of wealth and reputation-score CVs on the interaction-range exponent}

\begin{figure}[htbp]
  \centering
  \includegraphics[width=\linewidth]{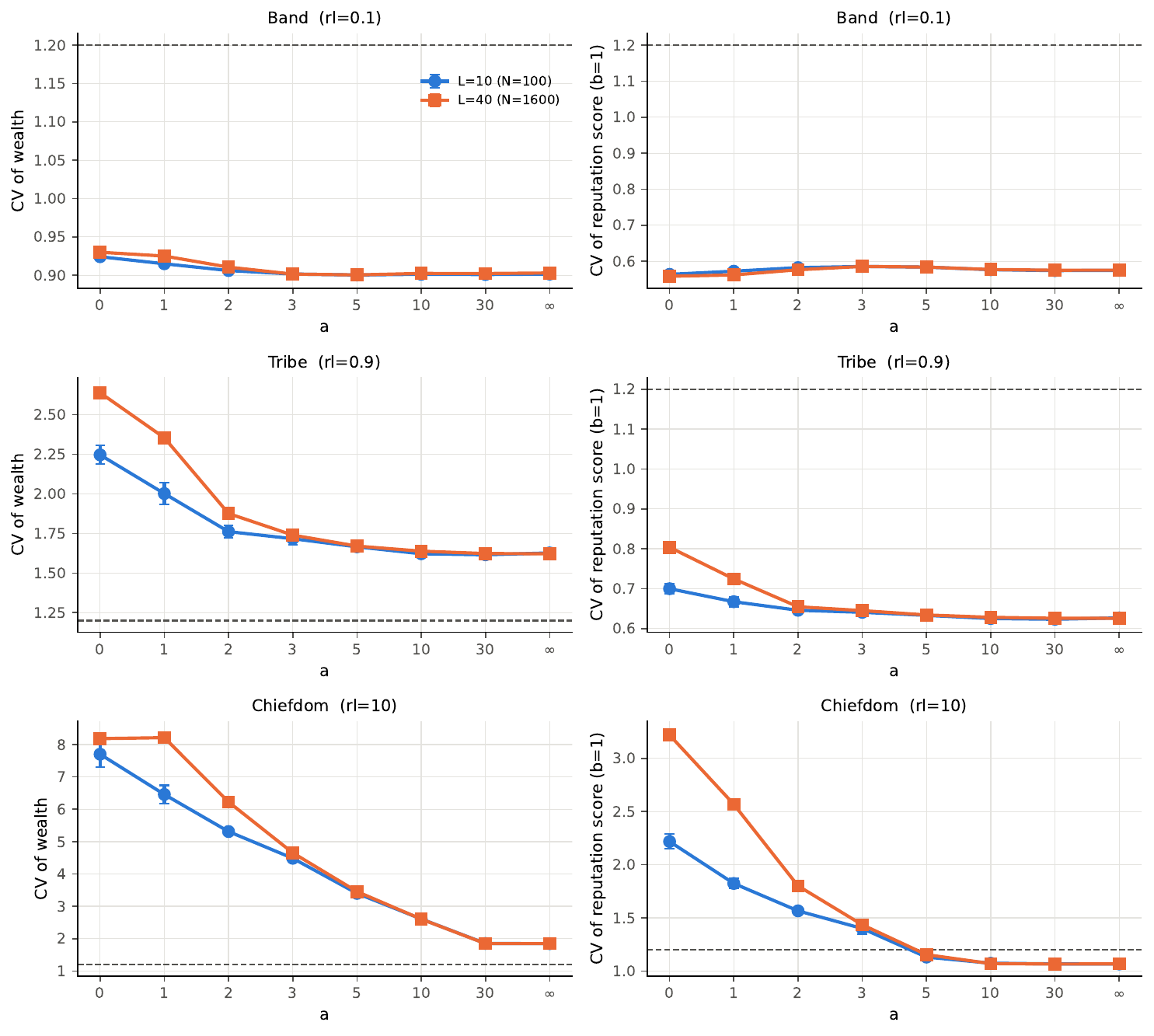}
  \caption{Dependence of the coefficient of variation (CV) of wealth (left) and reputation score (right) on the interaction-range exponent \(a\). The initial reputation score is set to \(b=1\). Rows from top to bottom correspond to Band \((rl=0.1)\), Tribe \((rl=0.9)\), and Chiefdom \((rl=10)\). Circles and squares represent \(L=10\) \((N=100)\) and \(L=40\) \((N=1600)\), respectively; \(a=\infty\) denotes the nearest-neighbor model. Each data point is the mean over five independent runs, with error bars indicating the standard deviation. The dashed line marks the classification threshold at \(\mathrm{CV}=1.2\).}
  \label{fig:cv-a-dependence}
\end{figure}

Figure~\ref{fig:cv-a-dependence} shows the \(a\) dependence of the CVs of wealth and reputation scores (\(b=1\)). For the Band parameter set, the CV of wealth ranges from 0.90 to 0.93, remaining below 1.2 for all values of \(a\), whereas for the Tribe and Chiefdom parameter sets, it exceeds 1.2 for all values of \(a\). Thus, the CV-based classification of the wealth distribution is independent of \(a\). The CV of reputation scores remains below 1.2 for all values of \(a\) for the Band and Tribe parameter sets. For the Chiefdom parameter set, however, it decreases with increasing \(a\) and falls below 1.2 between \(a=3\) and \(a=5\), decreasing from 1.40 to 1.13 for \(L=10\) and from 1.44 to 1.15 for \(L=40\). Thus, as \(a\) increases, the reputation score distribution for the Chiefdom parameter set changes in its CV-based classification from a power-law to an exponential distribution.

For the Tribe and Chiefdom parameter sets, the CVs of both wealth and reputation scores decrease with increasing \(a\) and approach constant values for sufficiently large \(a\). For the Chiefdom parameter set, the CVs of reputation scores and wealth reach approximately 1.07 for \(a\ge10\) and 1.85 for \(a\ge30\), respectively. For \(a\le2\), the CVs are larger for \(L=40\) than for \(L=10\). For example, at \(a=0\), the CVs of reputation scores for the Chiefdom parameter set are 2.22 for \(L=10\) and 3.22 for \(L=40\). The differences between the two system sizes are small for \(a\ge3\), and the CVs nearly coincide for \(a\ge10\).

\subsection{Dependence of the phase diagram on the interaction range}

\begin{figure}[htbp]
  \centering
  \includegraphics[width=\linewidth]{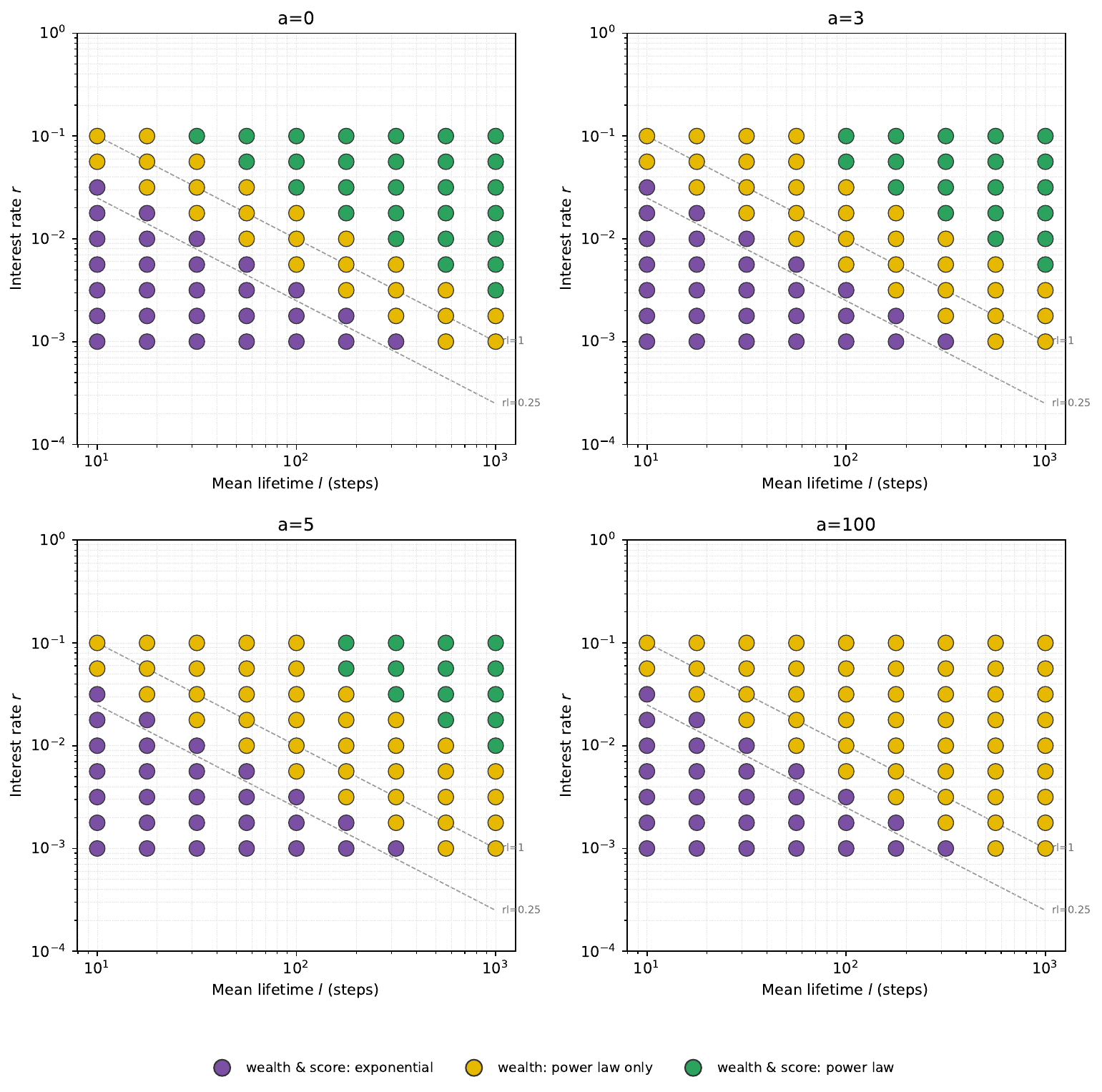}
  \caption{Phase diagrams in the \((r,l)\) parameter plane for (a) \(a=0\), (b) \(a=3\), (c) \(a=5\), and (d) \(a=100\). For each value of \(a\), the phases are governed primarily by \(rl\). As \(a\) increases, the Tribe--Chiefdom boundary shifts toward larger values of \(rl\). At \(a=100\), the Chiefdom phase is absent throughout the parameter region investigated.}
  \label{fig:phasediagram}
\end{figure}

Figure~\ref{fig:phasediagram} shows the phase diagrams for \(a=0\), 3, 5, and 100. For all values of \(a\), the phases are governed primarily by the product \(rl\), and parameter sets with the same value of \(rl\) are classified into the same phase except near the phase boundaries. The boundary at which the wealth distribution is classified as a power-law distribution according to the CV criterion is insensitive to \(a\). All 28 parameter sets with \(rl\le0.32\) are classified as Band, in which both wealth and reputation score distributions are classified as exponential distributions, for all values of \(a\). In contrast, the value of \(rl\) required for the reputation score distribution to be classified as a power-law distribution increases with \(a\). The number of parameter sets classified as Chiefdom, in which both distributions are classified as power-law distributions, decreases from 28 (\(rl\ge3.2\)) at \(a=0\) to 20 (\(rl\ge5.6\)) at \(a=3\) and 14 (\(rl\ge10\)) at \(a=5\). No parameter sets are classified as Chiefdom at \(a=100\).

\subsection{Effects of spatial locality on the phase boundaries}
\label{sec:spatial-boundaries}

We examine the changes in the phase diagram induced by spatial locality. Suppose the effective number of interaction partners per agent is \(z\) owing to spatial constraints.
\subsubsection{Band--Tribe phase boundary}

We first consider the phase boundary at which the wealth distribution changes from an exponential to a power-law distribution. In the original fully connected model, each agent is assumed to select a gift recipient approximately uniformly from the other \(N-1\) agents. Under this approximation, the variance of the interest-driven growth term in Eq.~\eqref{eq:mean-field-wealth} and that of fluctuations due to random exchanges are estimated as \(1/(1-2rl)\) and \(2-1/N\), respectively. Equation~\eqref{eq:wealth-transition} then yields \(rl=1/4\) in the large-population limit.

Even in the spatially localized model, the production rate, death rate, and interest income proportional to wealth remain unchanged. Thus, \(rl\) remains the relevant parameter governing multiplicative wealth growth. Under the assumption that the effective number of interaction partners is \(z\), we replace the finite-population correction \(1/N\) in the mean-field argument by \(1/z\). This gives the approximate transition condition
\begin{equation}              
  \frac{1}{1-2rl}>2-\frac{1}{z},
  \label{eq:spatial-wealth-transition}
\end{equation}
which gives the approximate condition for the wealth distribution to follow a power law as
\begin{equation}
  rl>\frac{z-1}{2(2z-1)}.
  \label{eq:spatial-wealth-boundary}
\end{equation}
In the nearest-neighbor limit \(a\to\infty\), each agent can interact with at most its four nearest neighbors, so that \(z=4\). The above estimate then yields
\begin{equation}
  rl>\frac{3}{14}\simeq0.214.
\end{equation}
Since this threshold differs only slightly from \(1/4=0.25\) in the fully connected limit, the phase boundary is expected to be largely insensitive to spatial structure. This estimate is consistent with the numerical result in Fig.~\ref{fig:phasediagram}, where the Band--Tribe phase boundary is nearly independent of \(a\).

\subsubsection{Tribe--Chiefdom phase boundary}

We next consider the phase boundary at which wealth disparity propagates to reputation disparity. In the original fully connected model, gifts that cannot be reciprocated immediately become frequent for \(rl>1\), and wealthier agents acquire larger claims. Since the reputation of a creditor increases at each time step during which repayment from a debtor is processed, the reputation growth rate becomes proportional to the wealth growth rate, as described by Eq.~\eqref{eq:score-wealth-growth}. Consequently, the power-law distribution of wealth propagates to that of reputation.

As in the analysis of the Band--Tribe boundary, suppose the effective number of interaction partners per agent is \(z\) owing to spatial constraints. Let \(D_i\) denote the number of debtors simultaneously repaying their debts to agent \(i\). We expect \(D_i\) to be typically of order \(z\). Since each repayment event from a debtor increases the reputation of the creditor by \(1/l\) per time step, considering only the contribution from debt repayment gives
\begin{equation}        
  \dot{s}_i
  =\frac{D_i}{l}.
  \label{eq:score-growth-bound}
\end{equation}
The contributions from ordinary gift-giving and immediate reciprocation are also of order \(O(1/l)\) per time step and do not increase with wealth. This argument suggests that stronger spatial locality suppresses the growth of reputation for large wealth \(w_i\), making the proportionality expressed by Eq.~\eqref{eq:score-wealth-growth} less likely to hold.

In the strict nearest-neighbor limit \(a\to\infty\), the number of possible interaction partners is at most four. Therefore, \(D_i\le4\), and the contribution of debt repayment to the reputation growth rate is bounded by
\begin{equation}        
  \dot{s}_i\le\frac{4}{l}.
\end{equation}
Even as the amount owed to a creditor increases, the reputation gained from each debtor remains \(1/l\) per time step, and the creditor cannot have more than four debtors simultaneously. Therefore, while the wealth growth rate increases with wealth, the reputation growth rate saturates, breaking the amplification mechanism from wealth to reputation expressed by \(\dot{s}_i\propto\dot{w}_i\).

The above arguments suggest that reducing the interaction range suppresses the propagation of wealth disparity to reputation disparity, even when the wealth distribution remains classified as a power-law distribution according to the CV criterion. For finite \(a\), the reduction in the effective number of partners provides a possible explanation for the shift of the Tribe--Chiefdom boundary toward larger values of \(rl\). In the nearest-neighbor limit, the strict upper bound on the reputation growth rate is consistent with the absence of the Tribe--Chiefdom phase boundary within the parameter region investigated in this study, as shown in Fig.~\ref{fig:phasediagram}.
\section{Summary and Discussion} \label{sec:summary}

We introduced distance-dependent interactions into the Itao--Kaneko model~\cite{Itao2024} to examine how spatial constraints modify its phase diagram. Relative to the fully connected model, spatial locality leaves the onset of wealth disparity nearly unchanged but suppresses the emergence of reputation disparity. The Tribe--Chiefdom transition shifts toward larger \(rl\) as interactions become more local and was not observed in the nearest-neighbor limit within the parameter range studied. Thus, spatial constraints can weaken the link between economic and social disparities in competitive gift-giving.

Motivated by systems with power-law long-range interactions~\cite{Fisher1972,Sak1973,Luijten2002}, we expected phase behavior specific to the distance-decay exponent. No such nontrivial long-range effect was evident in the parameter range studied; the observed changes admit an interpretation in terms of the effective number of interaction partners. This suggests that distance-dependent initialization alone may be insufficient to produce non-mean-field spatial effects in this model.

A natural next step is to combine geographical constraints with the evolution of social networks considered in the earlier Itao--Kaneko model~\cite{Itao2023}. Understanding how physical proximity and the formation and reorganization of social ties jointly affect disparities remains an open question.

\begin{acknowledgment}                 
  This research was supported by JSPS KAKENHI Grant Number JP26K06949. The computation was partly carried out using the facilities of the Supercomputer Center, Institute for Solid State Physics (ISSP), University of Tokyo.
\end{acknowledgment}

\bibliographystyle{jpsj}
\bibliography{reference}

\begin{thebibliography}{10}

\bibitem{Sherry1983}
J.~Sherry, John~F.: Journal of Consumer Research {\bfseries 10} (1983) 157.

\bibitem{Givi2023}
J.~Givi, L.~Birg, T.~M. Lowrey, and J.~Galak: Journal of Consumer Psychology
  {\bfseries 33} (2023) 529.

\bibitem{Bienenstock2004}
E.~J. Bienenstock and A.~J. Bianchi: Social Psychology Quarterly {\bfseries 67}
  (2004) 310.

\bibitem{Nowak1998}
M.~A. Nowak and K.~Sigmund: Nature {\bfseries 393} (1998) 573.

\bibitem{Roberts1998}
G.~Roberts: Proceedings of the Royal Society of London. Series B: Biological
  Sciences {\bfseries 265} (1998) 427.

\bibitem{Rouchier2001}
J.~Rouchier, M.~O'Connor, and F.~Bousquet: Journal of Artificial Societies and
  Social Simulation {\bfseries 4} (2001) 8.

\bibitem{Schnegg2006}
M.~Schnegg: International Journal of Modern Physics C {\bfseries 17} (2006)
  1067.

\bibitem{Ziegler2008}
R.~Ziegler: Social Networks {\bfseries 30} (2008) 107.

\bibitem{Aktipis2011}
C.~A. Aktipis, L.~Cronk, and R.~de~Aguiar: Human Ecology {\bfseries 39} (2011)
  131.

\bibitem{Hao2015}
Y.~Hao, D.~Armbruster, L.~Cronk, and C.~A. Aktipis: Evolution and Human
  Behavior {\bfseries 36} (2015) 265.

\bibitem{Bonabeau1995}
E.~Bonabeau, G.~Theraulaz, and J.-L. Deneubourg: Physica A: Statistical
  Mechanics and its Applications {\bfseries 217} (1995) 373.

\bibitem{Castellano2009}
C.~Castellano, S.~Fortunato, and V.~Loreto: Reviews of Modern Physics
  {\bfseries 81} (2009) 591.

\bibitem{Itao2023}
K.~Itao and K.~Kaneko: Humanities and Social Sciences Communications {\bfseries
  10} (2023) 188.

\bibitem{Itao2024}
K.~Itao and K.~Kaneko: {PLOS} Complex Systems {\bfseries 1} (2024) e0000001.

\bibitem{Barthelemy2011}
M.~Barth{\'e}lemy: Physics Reports {\bfseries 499} (2011) 1.

\bibitem{LibenNowell2005}
D.~Liben-Nowell, J.~Novak, R.~Kumar, P.~Raghavan, and A.~Tomkins: Proceedings
  of the National Academy of Sciences {\bfseries 102} (2005) 11623.

\bibitem{Lambiotte2008}
R.~Lambiotte, V.~D. Blondel, C.~de~Kerchove, E.~Huens, C.~Prieur, Z.~Smoreda,
  and P.~Van~Dooren: Physica A: Statistical Mechanics and its Applications
  {\bfseries 387} (2008) 5317.

\bibitem{Nowak1992}
M.~A. Nowak and R.~M. May: Nature {\bfseries 359} (1992) 826.

\bibitem{Pinheiro2022}
M.~Pinheiro: Journal of Artificial Societies and Social Simulation {\bfseries
  25} (2022) 5.

\bibitem{Kleinberg2000}
J.~M. Kleinberg: Nature {\bfseries 406} (2000) 845.

\bibitem{Fisher1972}
M.~E. Fisher, S.-k. Ma, and B.~G. Nickel: Physical Review Letters {\bfseries
  29} (1972) 917.

\bibitem{Sak1973}
J.~Sak: Physical Review B {\bfseries 8} (1973) 281.

\bibitem{Luijten2002}
E.~Luijten and H.~W.~J. Bl{\"o}te: Physical Review Letters {\bfseries 89}
  (2002) 025703.

\end{thebibliography}

\end{document}